\documentclass[11pt]{article}
\usepackage[T1]{fontenc}
\usepackage{lmodern}
\usepackage[letterpaper,margin=0.8in]{geometry}
\usepackage{amsmath}
\usepackage{booktabs}
\usepackage{microtype}
\usepackage{graphicx,tikz}
\definecolor{position}{HTML}{175884}
\definecolor{uniform}{HTML}{A34614}
\definecolor{guide}{HTML}{D3D6D9}
\definecolor{axis}{HTML}{616469}
\tikzset{paper/.style={x=1pt,y=1pt,font=\fontsize{8.5}{10}\selectfont,
  every node/.style={inner sep=0pt,outer sep=0pt},line cap=round}}
\newcommand{\intervaldata}[6]{%
  \expandafter\def\csname cell-#1-#2-#3\endcsname{\estimate{#1}{#4}{#5}{#6}}}
\intervaldata{position}{original}{B}{2.80761719}{2.11463764}{3.49093420}
\intervaldata{position}{original}{P}{2.83203125}{2.15637919}{3.49733626}
\intervaldata{position}{original}{M}{2.83203125}{2.15637919}{3.49733626}
\intervaldata{position}{nomination}{B}{2.80761719}{2.11463764}{3.49093420}
\intervaldata{position}{nomination}{P}{0.39062500}{-0.04104260}{0.82001140}
\intervaldata{position}{nomination}{M}{2.80761719}{2.11463764}{3.49093420}
\intervaldata{position}{ballot}{B}{0.39062500}{-0.04104260}{0.82001140}
\intervaldata{position}{ballot}{P}{2.84423828}{2.16737383}{3.51073224}
\intervaldata{position}{ballot}{M}{2.84423828}{2.16737383}{3.51073224}
\intervaldata{position}{combined}{B}{0.39062500}{-0.04104260}{0.82001140}
\intervaldata{position}{combined}{P}{0.39062500}{-0.04104260}{0.82001140}
\intervaldata{position}{combined}{M}{0.39062500}{-0.04104260}{0.82001140}
\intervaldata{position}{regret}{N}{2.84423828}{2.10165108}{3.57614492}
\intervaldata{position}{regret}{B}{2.45361328}{1.74387118}{3.15364465}
\intervaldata{position}{regret}{P}{2.41699219}{1.71156766}{3.11279089}
\intervaldata{position}{regret}{M}{0.00000000}{0.00000000}{0.10069667}
\intervaldata{uniform}{original}{B}{1.53808594}{0.89082956}{2.18041693}
\intervaldata{uniform}{original}{P}{1.53808594}{0.89082956}{2.18041693}
\intervaldata{uniform}{original}{M}{1.53808594}{0.89082956}{2.18041693}
\intervaldata{uniform}{nomination}{B}{1.53808594}{0.89082956}{2.18041693}
\intervaldata{uniform}{nomination}{P}{-0.01220703}{-0.46799921}{0.44364685}
\intervaldata{uniform}{nomination}{M}{1.53808594}{0.89082956}{2.18041693}
\intervaldata{uniform}{ballot}{B}{-0.01220703}{-0.46799921}{0.44364685}
\intervaldata{uniform}{ballot}{P}{1.55029297}{0.90147059}{2.19416400}
\intervaldata{uniform}{ballot}{M}{1.55029297}{0.90147059}{2.19416400}
\intervaldata{uniform}{combined}{B}{-0.01220703}{-0.46799921}{0.44364685}
\intervaldata{uniform}{combined}{P}{-0.01220703}{-0.46799921}{0.44364685}
\intervaldata{uniform}{combined}{M}{-0.01220703}{-0.46799921}{0.44364685}
\intervaldata{uniform}{regret}{N}{1.55029297}{0.83894193}{2.25612396}
\intervaldata{uniform}{regret}{B}{1.56250000}{0.96959619}{2.14784282}
\intervaldata{uniform}{regret}{P}{1.55029297}{0.95920029}{2.13385582}
\intervaldata{uniform}{regret}{M}{0.01220703}{0.00000000}{0.51185818}
\newcommand{\positionmark}[1]{\filldraw[draw=white,line width=.35pt,fill=position] (#1,0) circle (2.45pt);}
\newcommand{\uniformmark}[1]{\draw[uniform,fill=white,line width=1.05pt] (#1,0) ++(-1.88pt,-1.88pt) rectangle ++(3.76pt,3.76pt);}
\newcommand{\estimate}[4]{%
  \draw[#1,line width=.95pt] (#3,0)--(#4,0);
  \foreach \endpt in {#3,#4} \draw[#1,line width=.75pt] (\endpt,-2.2)--(\endpt,2.2);
  \csname #1mark\endcsname{#2}}
\newcommand{\pairplot}[3]{%
  \begin{scope}[yshift=#3pt]
    \begin{scope}[yshift=4pt]\csname cell-position-#1-#2\endcsname\end{scope}
    \begin{scope}[yshift=-4pt]\csname cell-uniform-#1-#2\endcsname\end{scope}
  \end{scope}}
\newcommand{\legendpair}[2]{%
  \begin{scope}[shift={(#1,#2)}]
    \draw[position,line width=.95pt] (-51,0)--(-37,0);\positionmark{-44}
    \node[right] at (-33,0) {Position};
    \draw[uniform,line width=.95pt] (5,0)--(19,0);\uniformmark{12}
    \node[right] at (23,0) {Uniform};
  \end{scope}}
\newcommand{\plotaxis}[1]{%
  \foreach \tick in {0,1,2,3,4} {
    \draw[guide,line width=.42pt] (\tick,0)--(\tick,84);
    \draw[axis,line width=.5pt] (\tick,0)--(\tick,-2.5);
    \node at (\tick,-9) {\tick};
  }
  \draw[axis,line width=.6pt] (0,0)--(0,84);
  \draw[axis,line width=.5pt] (#1,0)--(4,0);}

\usepackage[hidelinks]{hyperref}
\providecommand{\Description}[1]{}
\definecolor{OriginalBlue}{HTML}{175884}
\definecolor{ImitationRed}{HTML}{A34614}
\definecolor{OrdBlue}{HTML}{175884}
\definecolor{ForceRed}{HTML}{A34614}
\title{Strategic Imitation of Public Votes in a Hidden-Role Game}
\author{Jialiang Yao\textsuperscript{1}\\[4pt]
\small \textsuperscript{1}Department of Statistics and Operations Research,\\
\small University of North Carolina at Chapel Hill, Chapel Hill, NC, USA}
\date{}
\hypersetup{pdftitle={Strategic Imitation of Public Votes in a Hidden-Role Game},pdfauthor={Jialiang Yao}}

\begin{document}
\maketitle
\begin{abstract}
In the hidden-role game Mafia, a falsely accused civilian and a correctly identified mafia member both have reason to vote against their accuser. We tested whether the town benefits from checking that the voter also nominated the accuser. In a 16-player simulation with scripted agents, we varied which actions the mafia imitated and which actions civilians used as evidence. Across 8,192 paired openings with night targeting based on speaking order, matching nominations to ballots raised the town's win rate by 2.45 percentage points over using ballots alone when the mafia imitated only the ballot. When the mafia imitated only the nomination, matching gained 2.42 points over using nominations alone. Both gains persisted under uniform night targeting. Matching had the lowest estimated maximum regret among four fixed rules. Under joint imitation, however, all three evidence rules produced identical winners and often cast doubt on both claimants. We tested a selective rule for these conflicts. Civilians randomize between the two recommendations only if their baseline vote favors one of those targets. On 16,384 fresh openings under joint imitation, the selective rule improved on the original fallback by 1.87 points under order-based targeting and 0.70 points under uniform targeting. Its advantage over always randomizing remained uncertain under uniform targeting. Under order-based targeting, switching from always randomizing to the selective rule turned 56 losses into wins and seven wins into losses. In 43 of the 56 gains, only the selective rule triggered a runoff.
\end{abstract}
\par\smallskip\noindent\textbf{Keywords.} Computational social choice, strategic voting, hidden-role games, multiagent simulation.

\section{Introduction}
Two players claim to be police officers and recommend different eliminations. On the previous day, one of them accused a third player of being mafia. The accused player voted against the accuser. A civilian deciding whose recommendation to follow can consult both that ballot and the voter's earlier public nomination.

A falsely accused civilian knows that the accusation was wrong. A mafia member whom an officer correctly identified has much the same incentive to discredit the accuser. When the accusation precedes the accused player's turn to speak, that player can plan the nomination and the ballot together.

We vary whether an accused mafia member imitates the nomination, the ballot, or both. Civilians can consult either action alone or require both from the same player. Matching the two actions improves the town's win rate when the mafia imitates the single action that civilians would otherwise rely on. When the mafia imitates both, the record often implicates both claimants, leaving civilians to use their baseline rule. We first trace these changes in individual votes, then test two prespecified contrasts on fresh openings under two night policies.

Civilians can use the record only if both claimants survive the night and report again. To examine how the mafia's choice of victim affects this comparison, we replay each opening with and without imitation and identify the claimant pairs that return in both games. Under one night policy, imitation left the estimated value of the record unchanged. A comparison using principal stratification~\cite{principal} shows why. None of the 1,011 openings in which imitation changed play were among the 547 where the same pair returned in both games.

When both claimants face a challenge, choosing at random between their recommendations rules out votes for a third player. Such votes can determine who enters a runoff. In one opening, five civilians voted against a genuine officer, forcing a runoff between that officer and a mafia member. A second officer who would otherwise have been eliminated stayed in the game, and the town won. In another opening, five votes against an officer eliminated that officer outright.

We use the existing paired outcomes to compare rules that civilians could adopt before learning the mafia's script (Section~\ref{sec:regret}). On fresh openings, we then test when civilians should retain a vote outside the two recommendations (Section~\ref{sec:fallback}). We evaluate each rule by the town's final win rate and use the daily elimination records to trace how those outcomes arose.

\section{Related work}
Braverman, Etesami, and Mossel~\cite{mafia} show that adding a detective changes the balance between an informed minority and a larger coalition. Our investigative team is fixed. Civilians must decide which reported investigation to trust when even a dead player's role stays hidden. Carminati et al.~\cite{hidden} formalize how communication channels enter hidden-role equilibria. We hold the channel fixed and vary how agents use it.

\paragraph{Signals and commitment.}
In cheap-talk models, incentives shape what a receiver can learn from a sender's message~\cite{cheap}. A nomination here is public and nonbinding. A player remains free to vote differently. Matching is a consistency check that observers can verify after the ballot. It gives the earlier statement consequences for later trust without committing the voter to an action. A ballot also affects the tally, but signaling through it need not impose different costs on different types~\cite{spence}. Both a falsely accused civilian and an exposed mafia member may want the accuser eliminated.

\paragraph{Learning and controlled comparisons.}
Savin and Tsang~\cite{votes} train Werewolf agents to coordinate through iterative ballots. Serrino et al.~\cite{deeprole} study strategic reasoning about hidden teammates in Avalon, and Lan et al.~\cite{lan} study collaboration and confrontation among language-model agents in that game. Okada and Ito~\cite{okada} implement expert responses to rival seer claims in five-player Werewolf. Learning agents can select among proposed actions in Werewolf~\cite{xu} or learn to influence listeners in Among Us~\cite{sarkar}. We use fixed scripts to vary a mafia member's response to an accusation. Pairing games with the same deal and random draws lets us locate the first decision that changes and follow its consequences through the end of the game.

\paragraph{Runoff voting.}
The prospect of a second round can shape first-round incentives~\cite{bouton}. Our elimination rule resembles a same-system runoff with revoting~\cite{fitz}. Only a tie for first place triggers a second ballot, and only the tied players face elimination. We examine how the first ballot determines the runoff field when voters respond to conflicting evidence without planning for a second round.

\section{Game and policies}
\subsection{Information and collective choice}
The referee randomly assigns four police officers, four mafia members, and eight civilians to 16 seats. Officers and civilians form the town. The town wins when the last mafia member dies. The mafia wins when the last officer dies, even if civilians remain. Numerical parity alone does not end play.

Each night, officers jointly investigate one seat and share a binary mafia verdict. The mafia jointly choose one victim from the same pre-night state. Members of each organized team know their teammates. The mafia cannot directly distinguish officers from civilians. A civilian knows only their own role initially. Death reveals the seat and leaves the role hidden. If play continues, the first three deaths may yield last words, which can be false.

Living players speak clockwise starting after the most recent death. Structured messages distinguish a claimed investigation result, a nonbinding nomination, and a formal recommendation for the current vote. Players then cast irrevocable public ballots in speaking order. They may abstain and cannot vote for themselves. A unique plurality eliminates its target. A tie at the top permits one speech per tied candidate and one runoff restricted to those candidates. A second tie or an empty vote leaves everyone in play. Continued play entails another death at night, so repeated ties cannot lead to an infinite game.

An \emph{opening} is a role assignment and first-night play for one seed. A \emph{return} means that both original claimants survive and report again in ordinary speech on Day~2. We call an opening \emph{eligible} when at least one civilian can apply the cue at that day's first ballot after the checks below.

\begin{figure}[tbp]
\centering
\resizebox{.63\linewidth}{!}{%
\begin{tikzpicture}[paper]
  \draw[axis,->,>=stealth,line width=.65pt] (38,2)--(38,-83);
  \foreach \y/\phase in {0/Day 1,-53/Night 2,-74/Day 2}{
    \node[left] at (30,\y) {\textbf{\phase}};
    \fill[black] (38,\y) circle (1.8pt);
  }
  \node[right] at (46,0) {$A$ publicly accuses $X$ of being mafia.};
  \foreach \y in {-16,-32} \draw[position,fill=white,line width=1pt] (38,\y) circle (2.25pt);
  \node[right] at (46,-16) {$X$ may nominate $A$ on $X$'s turn.};
  \node[right] at (46,-32) {$X$ may vote for $A$ on the first ballot.};
  \draw[position,line width=.75pt] (198,-16)--(203,-16)--(203,-32)--(198,-32);
  \node[right,align=left,text=position] at (209,-24) {M requires\\both acts};
  \node[right] at (46,-53) {The mafia selects a victim.};
  \node[right,align=left] at (46,-78) {If both claimants report again, eligible civilians\\can use the Day 1 record to choose a target.};
\end{tikzpicture}%
}
\caption{Timing of a challenge. Both an innocent player and a mafia member can respond after hearing the accusation. Matching requires the same player to take both actions.}
\Description{After an accusation, the accused can nominate the accuser and later vote against the accuser. Returning claimants allow the record to be used the next day.}
\label{fig:timing}
\end{figure}
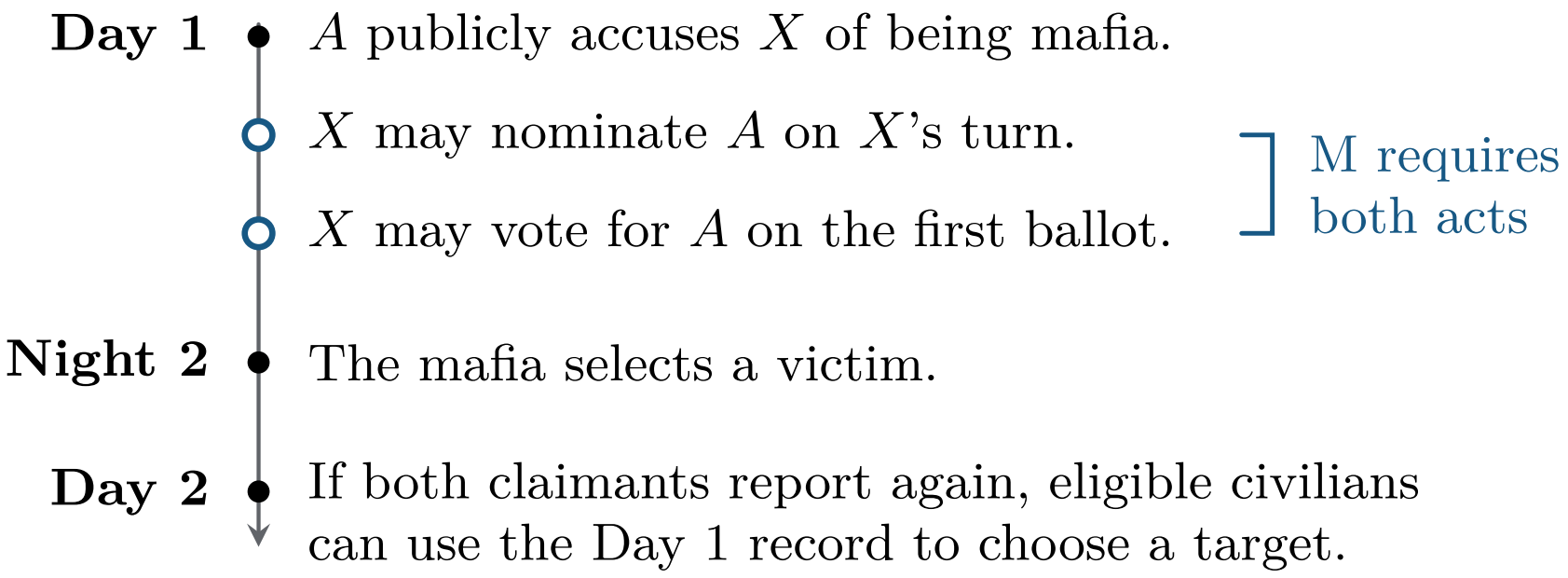

\subsection{What counts as a challenge?}
Let $A$ and $C$ be the two Day 1 claimants. For a player $X$ outside this pair, a \emph{countervote} against $A$ requires that $A$ publicly report $X$ as mafia in ordinary speech before $X$'s ordinary turn and that $X$ vote for $A$ on the completed first ballot. A runoff vote alone cannot qualify. The record persists even if $X$ dies that day.

We first compare N, B, and M on a civilian's first Day~2 ballot. Two further experiments add P. We describe the original rules here (Figures~\ref{fig:timing} and~\ref{fig:rule}). All retain the same checks for private evidence, corroborated accusations, protection of cleared players, and legal targets. Both original claimants must report again and be the two eligible sources of distinct legal recommendations. The civilian must still face an unresolved choice after the priority checks. Outside this decision all rules use the same policy.

\textbf{Baseline (N).} The civilian uses the existing ranking of eligible targets without giving priority to a countervote or to a report about a previously unnamed seat. This fallback can select a target other than either current recommendation.

\textbf{Ballot only (B).} A single qualifying countervote suffices to mark a claimant as challenged. If exactly one claimant is challenged, vote for the other claimant's recommended target. If both or neither are challenged, use N.

\textbf{Nomination only (P).} Use the same rule as B, replacing the countervote with a public nomination of the accuser during the accused player's ordinary turn after the accusation. The ballot need not match.

\textbf{Nomination and ballot (M).} Apply the same decision, counting a countervote only if the same voter also nominated the accuser during their ordinary turn after hearing the accusation.

A challenge records an observable action. It assigns no probability to a claimant's identity. A recommendation determines which target a source advocates. Only the civilian's eventual ballot contributes to the tally. In particular, a unique challenge can leave the ballot unchanged if the fallback already selects that target.

\begin{figure}[tbp]
\centering
\small
\begin{tabular}{@{}p{.19\linewidth}p{.73\linewidth}@{}}
\toprule
\textbf{At each turn} & \textbf{Civilian decision}\\
\midrule
Legal choices & Exclude the voter and dead players. Apply runoff restrictions, private refutation and protection of accepted clears.\\[3pt]
Baseline $b$ & Compute N's choice from the live record, giving priority to corroborated accusations. Break remaining Day~2 target ties in favor of the earlier speaker.\\[3pt]
Eligibility & Consult the record only on an unresolved first ballot on Day~2 with two returning sources and distinct admissible recommendations. Otherwise use $b$.\\[3pt]
Challenges & For each source, check the accused player's ballot (B), timely nomination (P), or both actions by that player (M).\\
\midrule
\textbf{Challenged} & \textbf{Vote under B, P or M}\\
\midrule
Neither & Keep $b$.\\
Exactly one & Follow the unchallenged source's recommendation.\\
Both & Keep $b$. Only this branch changes in the two extensions of M.\\
\bottomrule
\end{tabular}
\caption{How a civilian uses the record. The two extensions in Section~\ref{sec:fallback} change only the last branch of M. The baseline N always keeps $b$.}
\Description{The original evidence rules follow the unchallenged claimant if exactly one is challenged. In all other cases they use the baseline choice.}
\label{fig:rule}
\end{figure}

\subsection{Opening and response policies}
The \emph{original} policy uses its opening victim choice to favor late speaking positions for teammates and avoid a mafia first speaker when possible. Its ordinary play may already produce countervotes. The \emph{imitation} policy adds a response for an accused mafia member other than the team's first speaker. If a living non-teammate has already reported that member as mafia, the member uses their nomination slot to name the accuser and casts the corresponding first ballot. The policy cannot retroactively supply a nomination.

Both opponents use the same follow-up rule. On Night 2 the false claimant prepares a report using the public record, team roster, and planned victim, before seeing Day 2 speeches or any private police result. A fabricated guilty report recommends the accused player. A fabricated clear report recommends the rival claimant. The script assigns probability $1/2$ to each bluff. Separately, the police respond with probability $1/2$ at their first opportunity to answer a Day~1 claim made in last words by a known non-officer. The police inspection policy favors a living uninspected non-teammate farthest from the closest living officer, with uniform ties. The police spokesperson can publish the check. Civilians can nominate by positional rank or use admissible public recommendations. Under the original policy the mafia pool their votes when possible. Its spokesperson can copy a clear from last words or use the inherited forward bluff.

Each arm starts from a fresh simulator state. The random streams are keyed by seed, day, action phase, and actor. Decisions at the same key use the same source of randomness across arms. Each policy receives only its role-specific observation. The referee and later analysis code see the full assignment.

\section{Paired evaluation under protection}
\subsection{Screening and intervention}\label{sec:screen}
We screened 8,192 held-out seeds. Section~\ref{sec:code} lists the seed blocks for all experiments. Exactly two seats must issue ordinary Day 1 reports with distinct target--verdict pairs and both must survive the day. The same two seats must qualify under the original policy, the imitation policy, and an imitation variant that withholds a ballot switch if it costs the original target its lead or share of the lead. This third policy contributes no outcome arm. The screen uses public events. Offline checks confirmed one officer and one mafia member in each retained pair.

\begin{center}\footnotesize
$8{,}192$ seeds $\longrightarrow$ same living pair under three policies
$\longrightarrow$ $2{,}712$ retained seeds (33.1\%).
\end{center}

For each admitted opening the simulator first obtains the mafia's Night 2 choice. If the victim is a claimant, it redirects the kill to a randomly chosen living non-mafia player outside the pair. The substitute dies. This changes who can speak, vote, and be targeted later. Protection lasts for this night alone. All 2,712 retained seeds required redirection under both opponents.

Each seed supplies six games, for 16,272 completed games. Within an opponent the three civilian policies share the history up to the start of Day 2 voting. Later voters can react to earlier public ballots. Across opponents we match the seed and claimant identities, allowing Day 1 speech, ballots, and subsequent histories to differ. At least one civilian faced the eligible choice in 2,187 original and 2,185 imitation games per rule. We include all 2,712 openings per arm, including those where the rule cannot act.

\begin{table}[tbp]
\setlength{\belowcaptionskip}{5pt}
\caption{Town wins under Night 2 protection. Each arm has 2,712 openings. Entries after the win counts are paired differences in percentage points with simultaneous 95\% intervals. The final row subtracts the imitation contrast from the original contrast.}
\label{tab:wins}
\centering
\small
\begin{tabular*}{\textwidth}{@{\extracolsep{\fill}}lrrrccc@{}}
\toprule
Mafia policy & N wins & B wins & M wins & B minus N & M minus N & M minus B\\
\midrule
Original &416&578&580&$5.973\ [4.173,7.732]$&$6.047\ [4.289,7.761]$&$0.074\ [-0.251,0.412]$\\
Imitation &418&448&448&$1.106\ [0.003,2.197]$&$1.106\ [0.003,2.197]$&$0.000\ [-0.253,0.253]$\\
\midrule
\shortstack[l]{Original minus\\imitation} & & & &$4.867\ [3.022,6.674]$&$4.941\ [3.087,6.756]$&$0.074\ [-0.504,0.664]$\\
\bottomrule
\end{tabular*}
\end{table}

\subsection{Estimands and uncertainty}
Let $Y_{ir o}$ indicate a town win for seed $i$, rule $r$, and opponent $o$. For each opponent we average the paired differences $Y_{ir o}-Y_{is o}$ for B versus N, M versus N, and M versus B. We also subtract each imitation difference from its original counterpart within seed. For gains relative to N, a positive interaction means imitation reduced the gain.

The sampling unit is the seed. Treating admitted openings as independent draws from the screened simulator distribution, we construct simultaneous 95\% confidence intervals for all nine means. A within-opponent difference $D$ has magnitude at most $m=1$, and an interaction has $m=2$. We use
\[
 E[D]=\sum_{k=1}^{m}\left(\Pr(D\geq k)-\Pr(D\leq-k)\right).
\]
The six differences and three interactions involve $6(2)+3(4)=24$ tail probabilities. We bound each by a two-sided Clopper--Pearson interval with error $0.05/24$ by Bonferroni correction. For a lower bound we sum positive lower limits minus negative upper limits, reversing the choices for the upper bound. This includes unobserved tails and allows dependence across contrasts.

We prespecified an equivalence margin of one net town win per 100 openings, about 6.5\% of the baseline win rate under protection. Both limits of the interval for M minus B must lie within $(-1,+1)$ percentage points. The signed-tail intervals also cover paired interactions and retain positive width when no paired outcomes differ.

\subsection{How much value survives imitation?}
Against the original policy, town win rates under N, B, and M were 15.34\%, 21.31\%, and 21.39\%. Under imitation they were 15.41\%, 16.52\%, and 16.52\% (Table~\ref{tab:wins}). Imitation cost the town 130 wins under B and added two under N, so B's gain fell by $(130+2)/2712$, or 4.867 percentage points. M's gain fell by 4.941 points. Both retained a gain of 1.106 points under imitation, with a simultaneous 95\% interval of $[0.003,2.197]$.

The last cell of Table~\ref{tab:wins} measures how much more gain M lost than B. Subtracting B's attenuation from M's gives $4.941-4.867=0.074$ percentage points, with simultaneous 95\% interval $[-0.504,0.664]$. A negative difference would favor matching. The interval includes zero.

Holding the opponent fixed, M won two games that B lost against the original policy. Against imitation the winners matched seed by seed. Both M-minus-B intervals fit inside the prespecified $\pm 1$ point margin and the exploratory $\pm 0.5$ point margin. At the tighter margin, the interval for the difference in attenuation lay within the bounds under Position without redirection (Section~\ref{sec:natural}) and crossed them in the protected comparison.

If both claimants drew countervotes and only one vote matched a nomination, B would keep the baseline choice and M would follow the other claimant. In the protected runs the two rules counted the same number of two-sided challenges. Requiring a nomination reduced one-sided challenges from 9,528 to 5,761 against the original opponent and from 6,959 to 3,205 against imitation.

The mafia completed 1,361 matching responses. On 910 of those turns, the script replaced the vote the inherited policy would have cast at that point. On the other 451, the inherited vote already targeted the accuser after the nomination became public. Across eligible civilian ballots, the number with challenges to both claimants rose from 1,414 of 11,604 under the original policy to 4,600 of 11,593 under imitation. Both rules then used N. Where B counted exactly one challenge, the rule favored the genuine officer in 9,224 of 9,528 decisions under the original policy and 6,027 of 6,959 under imitation. Several civilians in the same game can face the same record.

Section~\ref{sec:factorial} varies the two mafia actions independently under Position.

B and M nevertheless eliminated different players on Day 2 in over 300 games per opponent. After examining play without protection, we return to the protected games in Section~\ref{sec:paths} to see what happened to the officers spared that day.

\begin{table}[tbp]
\setlength{\belowcaptionskip}{5pt}
\caption{Unredirected Night 2 choices. Each row includes all 8,192 seeds. Return counts both claimants reporting again. Eligible counts openings with at least one qualifying civilian decision. Gains are percentage points with simultaneous 95\% intervals.}
\label{tab:natural}
\centering\small\setlength{\tabcolsep}{4pt}
\begin{tabular*}{\textwidth}{@{\extracolsep{\fill}}llrrrcc@{}}
\toprule
Night priority & Day 1 policy & Return & Eligible & Town wins N / B / M & B minus N & M minus N\\
\midrule
Default & Original &0&0&1015 / 1015 / 1015&$0.00\ [-0.11,0.11]$&$0.00\ [-0.11,0.11]$\\
 & Imitation &0&0&1015 / 1015 / 1015&$0.00\ [-0.11,0.11]$&$0.00\ [-0.11,0.11]$\\
Position & Original &1963&1804&1884 / 2085 / 2089&$2.45\ [1.69,3.21]$&$2.50\ [1.78,3.22]$\\
 & Imitation &1962&1803&1882 / 1903 / 1903&$0.26\ [-0.22,0.73]$&$0.26\ [-0.22,0.73]$\\
Influence & Original &547&492&1441 / 1469 / 1469&$0.34\ [0.05,0.64]$&$0.34\ [0.05,0.64]$\\
 & Imitation &547&492&1441 / 1469 / 1469&$0.34\ [0.05,0.64]$&$0.34\ [0.05,0.64]$\\
\bottomrule
\end{tabular*}
\end{table}

\begin{figure}[tbp]
\centering
\begin{tikzpicture}[x=0.61in,y=0.42cm,font=\small]
\draw[gray!70,thin] (0,0.38) -- (0,9.2);
\draw[gray!45,thin] (-0.65,6.95) -- (8.15,6.95);
\draw[black!65,thin] (-0.65,0.38) -- (8.15,0.38);
\foreach \x in {0,2,4,6,8} {
  \draw[black!65] (\x,0.38) -- (\x,0.20) node[below,font=\footnotesize] {\x};
}
\node[below,align=center] at (3.75,-0.67) {Town win gain over N (percentage points)};
\node[anchor=east,font=\footnotesize] at (-0.78,8.500) {Protected~B};
\draw[OriginalBlue,line width=.65pt] (4.17292,8.670) -- (7.73213,8.670);
\draw[OriginalBlue,line width=.65pt] (4.17292,8.590) -- (4.17292,8.750);
\draw[OriginalBlue,line width=.65pt] (7.73213,8.590) -- (7.73213,8.750);
\fill[OriginalBlue] (5.97345,8.670) circle[radius=1.65pt];
\draw[ImitationRed,line width=.65pt] (0.00318,8.330) -- (2.19687,8.330);
\draw[ImitationRed,line width=.65pt] (0.00318,8.250) -- (0.00318,8.410);
\draw[ImitationRed,line width=.65pt] (2.19687,8.250) -- (2.19687,8.410);
\node[fill=ImitationRed,minimum size=3pt,inner sep=0pt] at (1.10619,8.330) {};
\node[anchor=east,font=\footnotesize] at (-0.78,7.690) {Protected~M};
\draw[OriginalBlue,line width=.65pt] (4.28930,7.860) -- (7.76111,7.860);
\draw[OriginalBlue,line width=.65pt] (4.28930,7.780) -- (4.28930,7.940);
\draw[OriginalBlue,line width=.65pt] (7.76111,7.780) -- (7.76111,7.940);
\fill[OriginalBlue] (6.04720,7.860) circle[radius=1.65pt];
\draw[ImitationRed,line width=.65pt] (0.00318,7.520) -- (2.19687,7.520);
\draw[ImitationRed,line width=.65pt] (0.00318,7.440) -- (0.00318,7.600);
\draw[ImitationRed,line width=.65pt] (2.19687,7.440) -- (2.19687,7.600);
\node[fill=ImitationRed,minimum size=3pt,inner sep=0pt] at (1.10619,7.520) {};
\node[anchor=east,font=\footnotesize] at (-0.78,6.250) {Default~B};
\draw[OriginalBlue,line width=.65pt] (-0.10564,6.420) -- (0.10564,6.420);
\draw[OriginalBlue,line width=.65pt] (-0.10564,6.340) -- (-0.10564,6.500);
\draw[OriginalBlue,line width=.65pt] (0.10564,6.340) -- (0.10564,6.500);
\fill[OriginalBlue] (0.00000,6.420) circle[radius=1.65pt];
\draw[ImitationRed,line width=.65pt] (-0.10564,6.080) -- (0.10564,6.080);
\draw[ImitationRed,line width=.65pt] (-0.10564,6.000) -- (-0.10564,6.160);
\draw[ImitationRed,line width=.65pt] (0.10564,6.000) -- (0.10564,6.160);
\node[fill=ImitationRed,minimum size=3pt,inner sep=0pt] at (0.00000,6.080) {};
\node[anchor=east,font=\footnotesize] at (-0.78,5.440) {Default~M};
\draw[OriginalBlue,line width=.65pt] (-0.10564,5.610) -- (0.10564,5.610);
\draw[OriginalBlue,line width=.65pt] (-0.10564,5.530) -- (-0.10564,5.690);
\draw[OriginalBlue,line width=.65pt] (0.10564,5.530) -- (0.10564,5.690);
\fill[OriginalBlue] (0.00000,5.610) circle[radius=1.65pt];
\draw[ImitationRed,line width=.65pt] (-0.10564,5.270) -- (0.10564,5.270);
\draw[ImitationRed,line width=.65pt] (-0.10564,5.190) -- (-0.10564,5.350);
\draw[ImitationRed,line width=.65pt] (0.10564,5.190) -- (0.10564,5.350);
\node[fill=ImitationRed,minimum size=3pt,inner sep=0pt] at (0.00000,5.270) {};
\node[anchor=east,font=\footnotesize] at (-0.78,4.000) {Position~B};
\draw[OriginalBlue,line width=.65pt] (1.69185,4.170) -- (3.20601,4.170);
\draw[OriginalBlue,line width=.65pt] (1.69185,4.090) -- (1.69185,4.250);
\draw[OriginalBlue,line width=.65pt] (3.20601,4.090) -- (3.20601,4.250);
\fill[OriginalBlue] (2.45361,4.170) circle[radius=1.65pt];
\draw[ImitationRed,line width=.65pt] (-0.22063,3.830) -- (0.73169,3.830);
\draw[ImitationRed,line width=.65pt] (-0.22063,3.750) -- (-0.22063,3.910);
\draw[ImitationRed,line width=.65pt] (0.73169,3.750) -- (0.73169,3.910);
\node[fill=ImitationRed,minimum size=3pt,inner sep=0pt] at (0.25635,3.830) {};
\node[anchor=east,font=\footnotesize] at (-0.78,3.190) {Position~M};
\draw[OriginalBlue,line width=.65pt] (1.77646,3.360) -- (3.21852,3.360);
\draw[OriginalBlue,line width=.65pt] (1.77646,3.280) -- (1.77646,3.440);
\draw[OriginalBlue,line width=.65pt] (3.21852,3.280) -- (3.21852,3.440);
\fill[OriginalBlue] (2.50244,3.360) circle[radius=1.65pt];
\draw[ImitationRed,line width=.65pt] (-0.22063,3.020) -- (0.73169,3.020);
\draw[ImitationRed,line width=.65pt] (-0.22063,2.940) -- (-0.22063,3.100);
\draw[ImitationRed,line width=.65pt] (0.73169,2.940) -- (0.73169,3.100);
\node[fill=ImitationRed,minimum size=3pt,inner sep=0pt] at (0.25635,3.020) {};
\node[anchor=east,font=\footnotesize] at (-0.78,1.750) {Influence~B};
\draw[OriginalBlue,line width=.65pt] (0.05156,1.920) -- (0.63726,1.920);
\draw[OriginalBlue,line width=.65pt] (0.05156,1.840) -- (0.05156,2.000);
\draw[OriginalBlue,line width=.65pt] (0.63726,1.840) -- (0.63726,2.000);
\fill[OriginalBlue] (0.34180,1.920) circle[radius=1.65pt];
\draw[ImitationRed,line width=.65pt] (0.05156,1.580) -- (0.63726,1.580);
\draw[ImitationRed,line width=.65pt] (0.05156,1.500) -- (0.05156,1.660);
\draw[ImitationRed,line width=.65pt] (0.63726,1.500) -- (0.63726,1.660);
\node[fill=ImitationRed,minimum size=3pt,inner sep=0pt] at (0.34180,1.580) {};
\node[anchor=east,font=\footnotesize] at (-0.78,0.940) {Influence~M};
\draw[OriginalBlue,line width=.65pt] (0.05156,1.110) -- (0.63726,1.110);
\draw[OriginalBlue,line width=.65pt] (0.05156,1.030) -- (0.05156,1.190);
\draw[OriginalBlue,line width=.65pt] (0.63726,1.030) -- (0.63726,1.190);
\fill[OriginalBlue] (0.34180,1.110) circle[radius=1.65pt];
\draw[ImitationRed,line width=.65pt] (0.05156,0.770) -- (0.63726,0.770);
\draw[ImitationRed,line width=.65pt] (0.05156,0.690) -- (0.05156,0.850);
\draw[ImitationRed,line width=.65pt] (0.63726,0.690) -- (0.63726,0.850);
\node[fill=ImitationRed,minimum size=3pt,inner sep=0pt] at (0.34180,0.770) {};
\fill[OriginalBlue] (5.5,2.1) circle[radius=1.65pt];
\node[anchor=west,font=\footnotesize] at (5.65,2.1) {Original};
\node[fill=ImitationRed,minimum size=3pt,inner sep=0pt] at (5.5,1.5) {};
\node[anchor=west,font=\footnotesize] at (5.65,1.5) {Joint imitation};
\end{tikzpicture}
\caption{Town win gains under the original opponent and joint imitation. The protected comparison uses 2,712 screened seeds. The other comparisons use the same 8,192 unscreened seeds in each arm of a separate experiment. Bars show simultaneous 95\% intervals within each experiment.}
\Description{Horizontal intervals show the gains from B and M under two opponents in the protected experiment and three unredirected night-policies. Joint imitation reduces both gains under protection and Position. The two estimates coincide under Default and Influence.}
\label{fig:gains}
\end{figure}
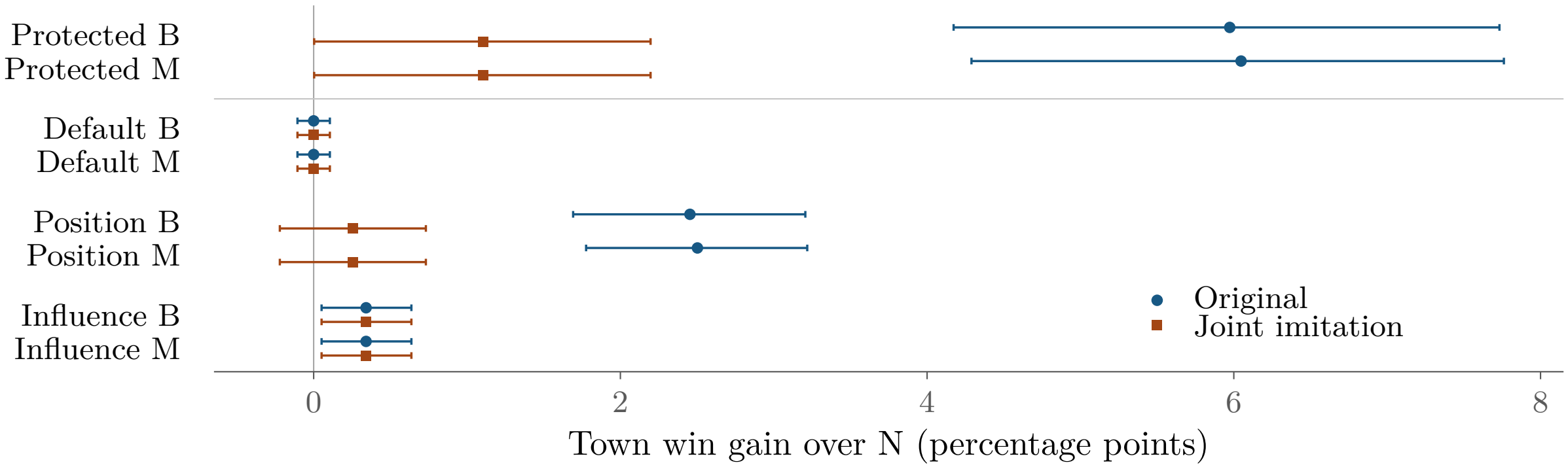

\section{When the mafia chooses the night victim}\label{sec:natural}
\subsection{A coverage audit}\label{sec:coverage}
In a separate block of 8,192 seeds, we retained the three-policy Day~1 screen from Section~\ref{sec:screen} and recorded the default Night 2 choice without redirection. The mafia prioritize living public claimants outside their team. In each of 2,720 matched openings this left exactly one candidate, whom the mafia selected. Offline role checks identified that player as the genuine officer. Last words cannot restore the victim's ordinary speaking turn.

Under each opponent, both claimants survived in 0 of 2,720 openings (marginal exact 95\% interval $[0,0.136\%]$). The next experiment tests whether other night priorities leave the pair alive often enough for the cue to affect all-opening payoffs.

\subsection{An all-opening comparison}
We crossed the same two Day 1 policies and three civilian rules with three Night 2 priorities on 8,192 new seeds. Each arm includes every opening, with no common Day 1 screen. We changed only the Night 2 priority across the three modes. The night-policy and factorial comparisons use the same reporting conventions in every arm.\footnote{When a player repeats last words containing both a target and a verdict, these experiments encode the message as an investigation report. This preserves the target, verdict, and timing. The earlier coverage audit stops at the night choice, before this continuation. The protected estimates use the original 16,272 completed games, whose histories were verified on replay.}

\textbf{Default} uses the claimant priority audited above. \textbf{Position} ranks living non-teammates as potential victims by the resulting speaking order. It favors a non-teammate speaking first and then maximizes teammates in the last four positions, with further positional tie breaks. \textbf{Influence} first counts how many other living non-teammates cast a Day 1 first ballot for the target of each candidate's formal recommendation. A candidate without a recommendation scores zero. The policy targets the highest score, breaking ties by Position. The score measures agreement with the recommendation, including any coincidental matches. Exact positional ties use a dedicated random draw.

The three policies choose among living non-teammates using public information and the mafia roster. The chosen victim dies. If both claimants survive, each gives its scripted follow-up report in ordinary speech on Day~2.

For a fixed opponent and night policy, let $S$ indicate that the pair returns and let $D$ be a rule's win indicator minus N's. The rules coincide outside $S$. Writing $\hat p_S$ for the observed return fraction, we have, for $\hat p_S>0$,
\[
 \overline D_{\rm all}=\hat p_S\,\overline D_{S}.
\]
If no pair returns, the sample difference across all openings is zero and the conditional difference is undefined. Within-opponent conditional comparisons use that opponent's own survivors. Conditional interactions require the same pair to survive under both opponents. A separate interval family jointly covers the three priorities and both populations with $3\times2\times24=144$ tail probabilities.

\subsection{Where imitation reduces the gain}
Under Default neither opponent retained a pair (Table~\ref{tab:natural}). Figure~\ref{fig:gains} compares the gain estimates on their respective denominators. Under Position, 1,963 of 2,657 Day 1 pairs returned against the original opponent and 1,962 of 2,656 against imitation. At least one civilian changed a vote under B relative to N in 1,280 and 759 openings, respectively.

Against the original opponent, B turned 208 losses into wins and seven wins into losses. The same 201 net wins give a gain of 10.24 points among 1,963 returns and 2.45 points across all 8,192 openings. Under imitation only 21 net wins remained. The all-opening gain of 0.26 points has an interval spanning zero.

Across all openings, imitation reduced the gain by 2.20 points for B $[1.39,2.99]$ and 2.25 for M $[1.43,3.05]$. M lost $0.05$ points more than B, with simultaneous interval $[-0.21,0.31]$. On the 1,962 common returns the corresponding reductions were 9.17 and 9.38 points. Thus the loss of value seen under protection also occurs under one unmodified night choice rule.

In opening 248000034 under Position, player 7 nominated and voted against false claimant 12 before the mafia killed 7 on Night~2. Against the original opponent, six civilians used 7's Day~1 actions to switch their votes from officer 11 to player 12. Both B and M turned a loss into a win. Under imitation, all three rules eliminated officer 11 and lost.

\subsection{Where the gain is lost}
Let $S$ denote a return, $E$ at least one eligible civilian first ballot, and $C$ a change in at least one actual civilian first ballot relative to N. Here $\hat p_{E\mid S}$ is the fraction of returns with an eligible ballot and $\hat p_{C\mid E}$ is the fraction of eligible openings with a changed ballot. Since $C\subseteq E\subseteq S$ and $D=0$ outside $C$, we obtain, for nonempty groups,
\[
 \overline D_{\rm all}
 = \hat p_S\,\hat p_{E\mid S}\,
   \hat p_{C\mid E}\,\overline D_C.
\]
The last factor is the net win difference among openings with changed ballots. The matched arms share the public prefix up to the first Day~2 ballot. Every opening without a changed civilian ballot had equal archived full histories under that rule and N. Table~\ref{tab:stages} follows each policy's openings through these stages. Because the policy can change which openings reach a stage, differences in the conditional rates also reflect the composition of each group.

\begin{table}[tbp]
\setlength{\belowcaptionskip}{5pt}
\caption{Stages of countervote value under the two unredirected night policies with returns. Entries are percentages, with net effects expressed in percentage points. Each row starts with 8,192 openings.}
\label{tab:stages}
\centering\small\setlength{\tabcolsep}{4pt}
\begin{tabular*}{\textwidth}{@{\extracolsep{\fill}}lllrrrrr@{}}
\toprule
Night policy & \shortstack[l]{Day 1\\opponent} & Rule & Return & \shortstack[c]{Eligible\\if returned} & \shortstack[c]{Changed\\if eligible} & \shortstack[c]{Net effect\\if changed} & \shortstack[c]{Net effect\\overall}\\
\midrule
Position & Original & B & 23.96 & 91.90 & 70.95 & 15.70 & 2.45\\
Position & Original & M & 23.96 & 91.90 & 48.56 & 23.40 & 2.50\\
Position & Imitation & B & 23.95 & 91.90 & 42.10 & 2.77 & 0.26\\
Position & Imitation & M & 23.95 & 91.90 & 19.91 & 5.85 & 0.26\\
Influence & Original & B & 6.68 & 89.95 & 92.89 & 6.13 & 0.34\\
Influence & Original & M & 6.68 & 89.95 & 27.64 & 20.59 & 0.34\\
Influence & Imitation & B & 6.68 & 89.95 & 92.89 & 6.13 & 0.34\\
Influence & Imitation & M & 6.68 & 89.95 & 27.64 & 20.59 & 0.34\\
\bottomrule
\end{tabular*}
\end{table}

Under Position, imitation barely changed return or eligibility rates. For B, the share of eligible openings with a changed ballot fell from 70.95\% to 42.10\%. Among openings with a changed ballot, the net gain fell from 15.70 to 2.77 points. Both measures also fell under M.

On Position's baseline trajectories, imitation increased eligible ballots with challenges to both claimants from 622 of 9,499 to 4,007 of 9,494 under either challenge definition. Those are votes where the cue leaves N in control. Where only one claimant was challenged, the share favoring the genuine officer fell from 97.57\% (7,935 of 8,133) to 83.67\% (4,545 of 5,432) under B, and from 96.81\% (5,182 of 5,353) to 66.89\% (1,792 of 2,679) under M.

\subsection{Why zero attenuation can be misleading}
Under Influence both rules gained 28 wins under each opponent. The 547 shared returns yielded a 5.12 point gain, or 0.34 points across all openings. B changed at least one ballot in 457 openings and M in 136. Despite these behavioral differences, switching the mafia script produced no change in the estimated gains.

Fix the night policy. For seed $i$, let $R_i(o)$ be the pair of returning seats under opponent $o$, or the empty set if the pair fails to return. We compare openings with $R_i(\mathrm{original})=R_i(\mathrm{imitation})\ne\emptyset$. This group is a union of principal strata indexed by seat pair~\cite{principal}. In the simulator we observe both potential returns by running the same seed twice with common random numbers. Membership depends on that pairing of random draws. It guarantees common claimants, while recommendations and civilian eligibility may still differ. We retain all openings for the overall payoff.

In an exploratory comparison, the hashes of public messages, completed ballots, deaths, and winners changed under at least one rule on the same 1,011 seeds for all three night policies. Under N the switch to imitation turned two wins into losses under Position and left every winner unchanged under Default and Influence. The 1,011 seeds included 852 of Position's 1,962 common returns and none of Influence's 547. All 547 were also common returns under Position, with identical recorded paths for the corresponding arms. Influence therefore left a set of common returns in which the imitation script never changed play. The conditional attenuation interval for either rule was $[-3.14,3.14]$ points.

\begin{table}[tbp]
\setlength{\belowcaptionskip}{5pt}
\caption{The mafia's forced-response actions under Position. Each row has all 8,192 openings. Gains are paired town win differences relative to N in percentage points with simultaneous 95\% intervals.}
\label{tab:factorial}
\centering\small\setlength{\tabcolsep}{4pt}
\begin{tabular*}{\textwidth}{@{\extracolsep{\fill}}lccrcc@{}}
\toprule
Day 1 policy & \shortstack[c]{Force\\nomination} & \shortstack[c]{Force\\ballot} & \shortstack[c]{Town wins\\N / B / M} & B minus N & M minus N\\
\midrule
Original     & No  & No  & 1936 / 2157 / 2159 & $2.698\ [1.995,3.391]$  & $2.722\ [2.043,3.392]$\\
Nomination   & Yes & No  & 1936 / 2157 / 2157 & $2.698\ [1.995,3.391]$  & $2.698\ [1.995,3.391]$\\
Ballot       & No  & Yes & 1933 / 1966 / 2159 & $0.403\ [-0.025,0.827]$ & $2.759\ [2.076,3.433]$\\
Combined     & Yes & Yes & 1933 / 1966 / 1966 & $0.403\ [-0.025,0.827]$ & $0.403\ [-0.025,0.827]$\\
\bottomrule
\end{tabular*}
\end{table}

\section{Separating nominations and ballots}
\label{sec:factorial}
\subsection{Factorial design}
We use the Position policy without Night 2 redirection and cross two binary switches for the mafia's Day 1 response. Each switch forces one action at its existing slot. An eligible player is a mafia member other than the team's first speaker who has heard a living non-teammate report them as mafia by their own ordinary speaking turn. At that turn the script records the last eligible accuser. The nomination switch names this player in the actor's own nomination slot. The ballot switch votes for the same player on the first ballot. It is available even when the actor did not nominate the accuser. With either switch off, the inherited policy acts on the public history of that branch. Its ordinary action can still match the forced action.

All four opponents face N, B, and M on the same 8,192 fresh seeds. All openings enter the analysis. Let $G_r(n,b)$ be the win gain of civilian rule $r$ over N, where $n$ and $b$ indicate forced nomination and voting. For example, attenuation from nomination with voting already forced is $G_r(0,1)-G_r(1,1)$. The joint attenuation beyond the sum of the two isolated attenuations is $G_r(1,0)+G_r(0,1)-G_r(0,0)-G_r(1,1)$. Paired signed-tail intervals jointly cover eight gains, eight simple effects, and two interactions (64 tail probabilities). The prespecified practical margin for the added effect of nomination when voting is forced is 0.5 percentage points. A post hoc contrast compares M's advantage over B under ballot-only and joint imitation,
\[
 \Delta=[G_M(0,1)-G_B(0,1)]-[G_M(1,1)-G_B(1,1)].
\]
Both baselines cancel. Its interval uses a family of 68 signed-tail probabilities, adding four for $\Delta$ to the original 64.

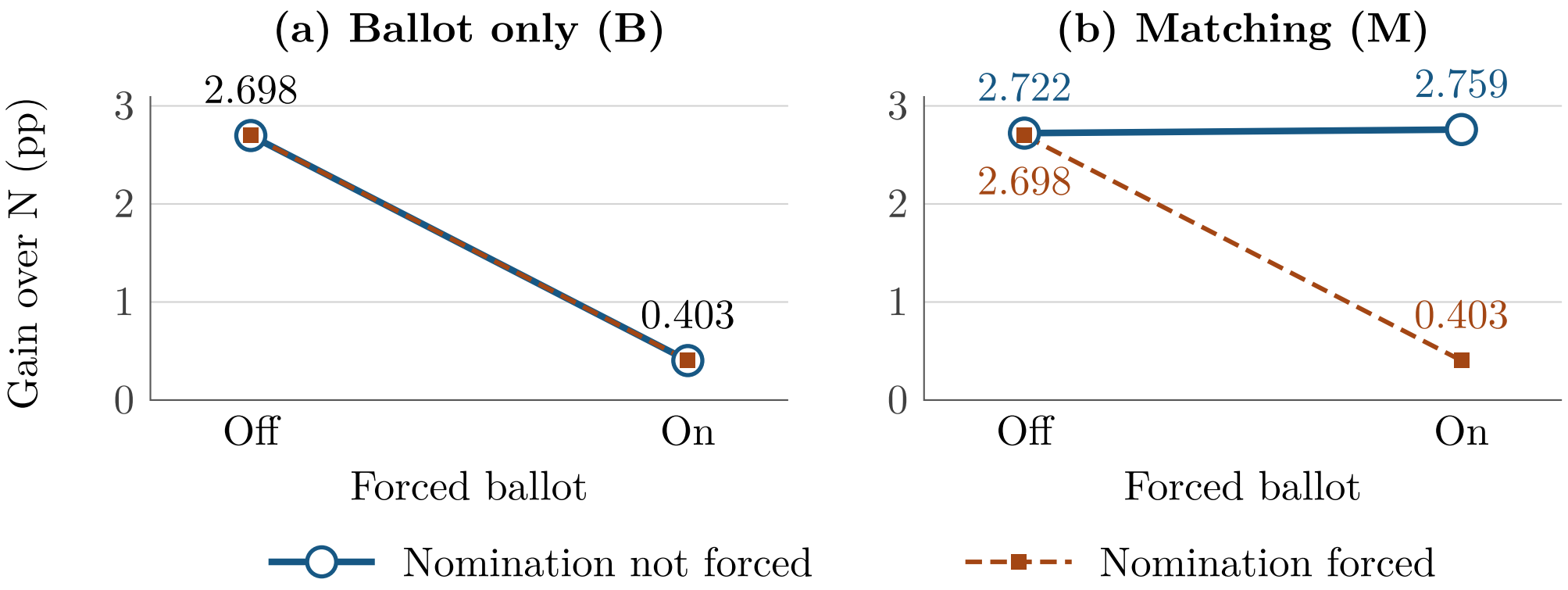
\begin{figure}[t]
\centering
\begin{tikzpicture}[x=1cm,y=0.83cm,font=\small\rmfamily,
   ordinary/.style={draw=OrdBlue,line width=1.6pt},
   forced/.style={draw=ForceRed,line width=1.1pt,dash pattern=on 4pt off 2pt}]
\node[rotate=90] at (-1.05,1.5) {Gain over N (pp)};
\begin{scope}[xshift=0.0cm]
\node[font=\small\rmfamily\bfseries] at (2.7,3.76) {(a) Ballot only (B)};
\foreach \tick in {0,1,2,3}{
 \draw[black!17] (0,\tick) -- (5.4,\tick);
 \node[left,text=black!75] at (0,\tick) {\tick};
}
\draw[black!65] (0,3.1) -- (0,0) -- (5.4,0);
\node[below] at (0.85,0) {Off};
\node[below] at (4.55,0) {On};
\node at (2.7,-0.87) {Forced ballot};
\draw[ordinary] (0.85,2.6977539) -- (4.55,0.4028320);
\draw[forced] (0.85,2.6977539) -- (4.55,0.4028320);
\foreach \xx/\yy in {0.85/2.6977539,4.55/0.4028320}
 \draw[draw=OrdBlue,fill=white,line width=1pt] (\xx,\yy) circle[radius=3.5pt];
\foreach \xx/\yy in {0.85/2.6977539,4.55/0.4028320}
 \fill[ForceRed] (\xx,\yy) ++(-1.8pt,-1.8pt) rectangle ++(3.6pt,3.6pt);
\node[above=4pt] at (0.85,2.6977539) {2.698};
\node[above=4pt] at (4.55,0.4028320) {0.403};
\end{scope}
\begin{scope}[xshift=6.55cm]
\node[font=\small\rmfamily\bfseries] at (2.7,3.76) {(b) Matching (M)};
\foreach \tick in {0,1,2,3}{
 \draw[black!17] (0,\tick) -- (5.4,\tick);
 \node[left,text=black!75] at (0,\tick) {\tick};
}
\draw[black!65] (0,3.1) -- (0,0) -- (5.4,0);
\node[below] at (0.85,0) {Off};
\node[below] at (4.55,0) {On};
\node at (2.7,-0.87) {Forced ballot};
\draw[ordinary] (0.85,2.7221680) -- (4.55,2.7587891);
\draw[forced] (0.85,2.6977539) -- (4.55,0.4028320);
\foreach \xx/\yy in {0.85/2.7221680,4.55/2.7587891}
 \draw[draw=OrdBlue,fill=white,line width=1pt] (\xx,\yy) circle[radius=3.5pt];
\foreach \xx/\yy in {0.85/2.6977539,4.55/0.4028320}
 \fill[ForceRed] (\xx,\yy) ++(-1.8pt,-1.8pt) rectangle ++(3.6pt,3.6pt);
\node[above=4pt,text=OrdBlue] at (0.85,2.7221680) {2.722};
\node[below=4pt,text=ForceRed] at (0.85,2.6977539) {2.698};
\node[above=4pt,text=OrdBlue] at (4.55,2.7587891) {2.759};
\node[above=4pt,text=ForceRed] at (4.55,0.4028320) {0.403};
\end{scope}
\draw[ordinary] (1,-1.65) -- (1.9,-1.65);
\draw[draw=OrdBlue,fill=white,line width=1pt] (1.45,-1.65) circle[radius=3.5pt];
\node[right] at (2,-1.65) {Nomination not forced};
\draw[forced] (6.9,-1.65) -- (7.8,-1.65);
\fill[ForceRed] (7.35,-1.65) ++(-1.8pt,-1.8pt) rectangle ++(3.6pt,3.6pt);
\node[right] at (7.9,-1.65) {Nomination forced};
\end{tikzpicture}
\caption{Interaction between forced mafia actions under Position. Each point is the gain in town win rate over the corresponding baseline across 8,192 openings. The lines coincide for B. For M, forcing the ballot reduces the gain only when the nomination is also forced. Table~\ref{tab:factorial} gives simultaneous intervals.}
\Description{For B both lines fall from 2.698 to 0.403 points. For M the unforced nomination line rises from 2.722 to 2.759 and the forced line falls from 2.698 to 0.403.}
\label{fig:interaction}
\end{figure}

\subsection{The matching rule resists a ballot switch alone}
Figure~\ref{fig:interaction} shows why the same ballot switch has different consequences for the two rules. For B the two lines coincide. For M they separate when the ballot is forced, because only the matching nomination turns that vote into a qualifying challenge.
All four policies left the same claimant pair to report again in the same 1,996 openings (24.37\%). With no forced nomination, forcing the ballot reduced B's all-opening gain by 2.295 points $[1.587,3.000]$. With voting already forced, adding the nomination left B's outcomes identical seed by seed. The corresponding interval $[-0.192,0.192]$ lies within the prespecified practical margin.

For M, the two actions changed the gain little when applied separately. Nomination alone reduced it by 0.024 points $[-0.191,0.246]$, and estimated attenuation from voting alone was $-0.037$ points $[-0.269,0.190]$. Adding nomination to forced voting reduced M's gain by 2.356 points $[1.641,3.068]$. The joint reduction exceeded the sum of the individual reductions by 2.332 points $[1.428,3.232]$. Adding nomination with the ballot already forced reduced M's advantage over B by 2.356 points (post hoc $\Delta$, expanded-family interval $[1.637,3.072]$). Under full imitation both receivers kept a gain of 0.403 points, with identical winners on the matched seeds (Table~\ref{tab:factorial}). N won three fewer games under Combined than under Original. Its winners matched seed by seed under Ballot and Combined.

At 1,584 legal response opportunities the mafia cast 570 countervotes on its own, 567 with matching nominations. Forcing nomination alone therefore added only three matching records. Forcing the ballot redirected 1,014 votes from their inherited targets, and 1,017 of the 1,584 resulting countervotes still had no matching nomination. Under B, forcing the ballot raised the frequency of two-sided challenges from 521 of 9,768 eligible civilian decisions to 4,005 of 9,767. Under M the count stayed at 521 until the nomination was forced too, when it rose to 4,005. These decision counts use N's trajectory.

\subsection{How a second challenge changes the vote}
Table~\ref{tab:transitions} pairs Ballot and Combined in the same factorial experiment. For this exploratory comparison, we grouped openings by the challenges M would recognize on N's path, then compared actual eliminations and winners under M. All eligible civilians saw the same pattern within each arm and opening. The intervention varied the mafia's nomination policy, with the subsequent civilian decisions recorded as outcomes.

\begin{table}[htbp]
\setlength{\belowcaptionskip}{5pt}
\caption{Day 2 and terminal outcomes under M when the mafia adds a nomination to a forced ballot. Each opening counts once. No town loss became a win.}
\label{tab:transitions}
\centering\small
\setlength{\tabcolsep}{3pt}
\begin{tabular*}{\linewidth}{@{\extracolsep{\fill}}lrrr@{}}
\toprule
Claimants challenged & Openings & Different Day 2 exile & Town win to loss\\
\midrule
False only $\to$ both & 701 & 380 & 183\\
Neither $\to$ genuine only & 111 & 42 & 10\\
Unchanged, eligible & 1,042 & 0 & 0\\
Ineligible in both & 6,338 & 0 & 0\\
\midrule
All openings & 8,192 & 422 & 193\\
\bottomrule
\end{tabular*}
\end{table}

Adding the nomination turned 193 town wins into losses. In 183 of these openings (94.8\%), only the false claimant initially faced a challenge. Once both claimants faced challenges, M fell back to N. In all 183 replays, M matched N's recorded trajectory under joint imitation, and the town expelled the genuine claimant on Day~2 instead of a mafia member.

In the other ten, neither claimant initially faced a challenge. Only the genuine claimant faced one after the nomination. The town expelled four officers and six civilians instead of mafia members. The two groups account for 2.234 and 0.122 percentage points of the 2.356-point decline across all 8,192 openings.

In seed 250000003, a civilian nominated and voted against the false claimant. A mafia member voted against the genuine officer. M initially counted only the civilian's challenge and the town won. When the mafia member also nominated the officer, M counted both challenges and the town expelled the officer.

\section{What does matching add to either action alone?}\label{sec:holdouts}
A matching rule may look effective simply because nominations alone are informative. To test what the ballot adds, we introduced P and crossed N, B, P, and M with the same four opponents. We froze two new blocks of 8,192 consecutive openings each. The first retained Position. The second used Uniform, drawing the Night~2 victim uniformly from all living non-teammates of the mafia. Neither block redirected the chosen victim. All other policies, including follow-up reports, stayed fixed. Each seed supplies 16 outcomes with a common history up to Day~2 voting within each opponent.

Let $(M-R)_a$ denote the mean paired difference in town win indicators between M and rule $R$ against opponent $a$. We prespecified two contrasts in each block, expressed in percentage points.
\[
\begin{aligned}
\Delta_B&=(M-B)_{\rm Ballot}-(M-B)_{\rm Combined},\\
\Delta_P&=(M-P)_{\rm Nomination}-(M-P)_{\rm Original}.
\end{aligned}
\]
The first repeats the earlier post hoc contrast on new data. The second tests whether forcing a nomination increases the value of checking the ballot. Within each block we applied the signed-tail method to both primary contrasts (eight tails). A separate 95\% family covered the three gains over N and M minus P under each opponent (32 tails). We required a positive lower primary bound for each directional claim and a full secondary interval strictly inside $\pm0.5$ points for M--P equivalence.

\begin{table}[htbp]
\setlength{\belowcaptionskip}{5pt}
\caption{Prespecified contrasts in percentage points. Each row uses a separate family of simultaneous 95\% intervals for two paired contrasts on 8,192 openings.}
\label{tab:holdouts}
\centering
\small
\setlength{\tabcolsep}{2pt}
\begin{tabular*}{\linewidth}{@{\extracolsep{\fill}}lcc@{}}
\toprule
Night 2 & $\Delta_B$ & $\Delta_P$\\
\midrule
Position & $2.454\ [1.823,3.075]$ & $2.417\ [1.790,3.035]$\\
Uniform & $1.563\ [1.024,2.094]$ & $1.550\ [1.013,2.080]$\\
\bottomrule
\end{tabular*}
\end{table}

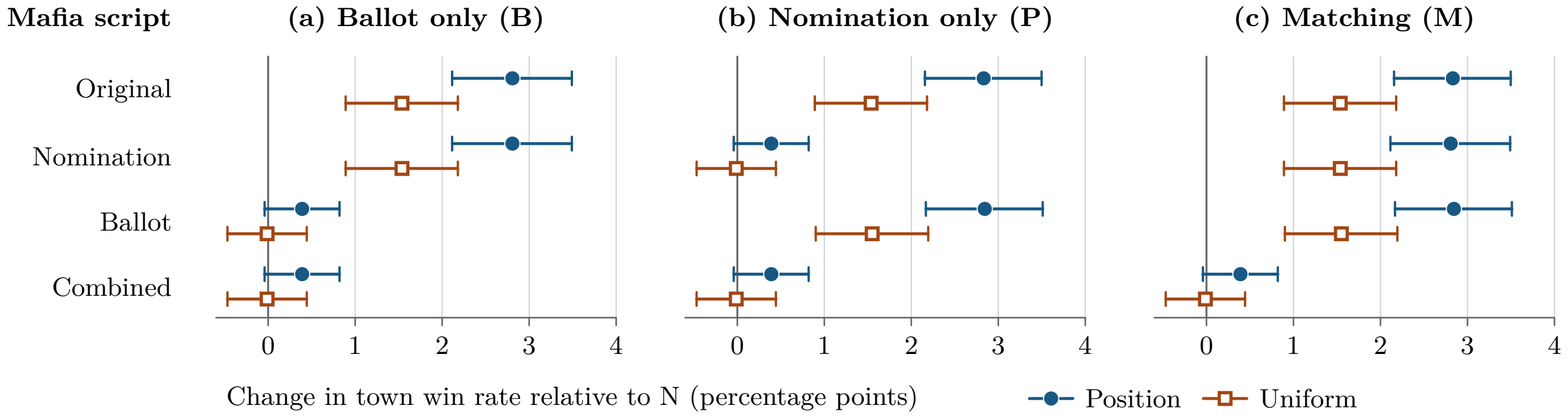
\begin{figure}[tbp]
\centering
\resizebox{.99\linewidth}{!}{%
\begin{tikzpicture}[paper]
  \node[left] at (53,96) {\textbf{Mafia script}};
  \foreach \y/\script in {73/Original,52/Nomination,31/Ballot,10/Combined}
    \node[left] at (53,\y) {\script};
  \foreach \origin/\rule/\titletext in {84/B/{(a) Ballot only (B)},235/P/{(b) Nomination only (P)},386/M/{(c) Matching (M)}}{
    \begin{scope}[xshift=\origin pt,x=28pt]
      \node at (1.7,96) {\textbf{\titletext}};
      \plotaxis{-.6}
      \pairplot{original}{\rule}{73}
      \pairplot{nomination}{\rule}{52}
      \pairplot{ballot}{\rule}{31}
      \pairplot{combined}{\rule}{10}
    \end{scope}
  }
  \node at (182,-26) {Change in town win rate relative to N (percentage points)};
  \legendpair{380}{-26}
\end{tikzpicture}%
}
\caption{Town win gains over N. Each night policy uses a separate block of 8,192 openings shared across all three panels. Bars show simultaneous 95\% intervals within each night policy's secondary family. Compare the Ballot row across (a) and (c) and the Nomination row across (b) and (c).}
\Description{Matching retains its gain under either isolated switch. Under Combined all three point estimates coincide within each night policy.}
\label{fig:holdouts}
\end{figure}

Both lower bounds exceeded zero in each block (Table~\ref{tab:holdouts}). M and B agreed on every winner under Combined, and M and P agreed on every winner under Original. Because the two reference differences were zero in these samples, the point estimates also equal M's direct advantage over B against Ballot and over P against Nomination. The table's intervals apply to the contrasts, which include uncertainty in the reference differences.

Figure~\ref{fig:holdouts} separates the gains of the three rules. Against Ballot, M won 201 more games than B under Position and 128 more under Uniform. Under Nomination, M won 198 more games than P under Position and 127 more under Uniform. The direct M-minus-P differences were 2.417 points $[1.774,3.051]$ and 1.550 points $[1.011,2.082]$. Under Original, Ballot, and Combined, M and P had identical recorded paths on every seed in both blocks. Each corresponding interval was $[-0.087,0.087]$, inside the equivalence margin.

The public record helps explain this difference. Against Nomination under Uniform, P registered challenges to both claimants in 4,281 of 10,680 eligible civilian decisions. Requiring the corresponding vote reduced this count to 1,376. Where just one claimant faced a challenge, the other was the genuine officer in 2,103 of 2,957 decisions for P (71.1\%) and 5,008 of 5,405 for M (92.7\%). These counts use N's trajectory. Several voters may see the same evidence in one game.

Under Combined, B, P, and M agreed on every winner. Relative to N, all three gained 32 wins under Position (0.391 points $[-0.041,0.820]$) and lost one under Uniform ($-0.012$ points $[-0.468,0.444]$). Neither interval rules out zero. The comparison between night policies is descriptive because the blocks use different openings.

\paragraph{Coverage and reversals.}
All four opponents retained the same claimant pair in 1,998 openings under Position and 2,442 under Uniform. Each Uniform opponent had 2,443 returns in total. At least one civilian was eligible in 1,838 Position openings per opponent and 2,009--2,011 Uniform openings. More opportunities to consult the record thus coexisted with smaller estimated gains. On the common Uniform returns, the descriptive contrasts were 5.24 and 5.20 points for $\Delta_B$ and $\Delta_P$.

Repeating the exploratory breakdown of Table~\ref{tab:transitions}, adding a nomination to a forced ballot under M turned 205 wins into losses and four losses into wins under Position. Under Uniform the counts were 132 and four. A challenge to the false claimant alone became a challenge to both in 191 of the 205 adverse reversals (93.2\%) and 114 of the 132 (86.4\%). The remaining adverse reversals went from neither claimant to the officer alone. The dominant pattern persisted even though reversals now occurred in both directions.

\paragraph{Joint versus isolated actions.}
Under Uniform we prespecified a third 95\% family for total attenuation and the interaction in Section~\ref{sec:factorial} for each rule (36 tails). From Original to Combined, all three gains fell by 1.550 points $[0.917,2.176]$. The reduction beyond the sum of the two isolated reductions was 1.563 points $[0.750,2.368]$ for M, 0.000 $[-0.355,0.355]$ for B and 0.012 $[-0.355,0.384]$ for P. Only the matching rule showed a clear additional loss when both actions were forced.

\section{When eliminations change but winners agree}
\label{sec:paths}
\subsection{Daily outcomes in the same games}
We return to the protected comparison in Section~\ref{sec:screen}. We replayed all 16,272 games in that cohort and checked their event histories and winners against the archive. This descriptive audit follows the original paths on the same openings. We count a daytime mafia elimination whether it occurs on the first ballot or in a runoff. A day with a vote and no elimination stays in the denominator. A game ending overnight contributes no ballot that day.

\begin{table}[htbp]
\setlength{\belowcaptionskip}{5pt}
\caption{Mafia eliminations divided by games reaching the first ballot that day. The last column gives cumulative mafia eliminations per original opening through that day, in B and M order.}
\label{tab:days}
\centering\small
\begin{tabular}{@{}lcrrc@{}}
\toprule
Opponent & Day & B & M & Mean B / M\\
\midrule
Original & 2 &2469/2712&2156/2712&1.286 / 1.171\\
 &3&1832/2712&1885/2711&1.962 / 1.866\\
 &4&1704/2453&1690/2390&2.590 / 2.489\\
\midrule
Imitation &2&2182/2712&1867/2712&1.177 / 1.061\\
 &3&1904/2712&1957/2711&1.879 / 1.782\\
 &4&1710/2446&1696/2383&2.510 / 2.408\\
\bottomrule
\end{tabular}
\end{table}

Before the rules could act, the original and imitation arms respectively eliminated 1,019 and 1,010 mafia members on Day 1 under each rule. On Day 2, switching from M to B changed 1,808 civilian ballots against the original opponent and 1,795 against imitation. The eliminated seat changed in 317 and 315 games. The net increase in mafia eliminations was 313 and 315, respectively (Table~\ref{tab:days}).

On Day 3 the daily rate was lower under B against both opponents. By Day 4 more B games still reached a vote. Because prior decisions affect who survives to vote, the daily rates compare different sets of games. We also count cumulative mafia eliminations from Day 1, carrying the final tally forward after termination and dividing by all 2,712 openings. By Day 4 B still averaged about 0.10 more mafia eliminations per opening against either opponent.

\subsection{Following the spared officer}
In 315 openings, M eliminated an officer and B eliminated a mafia member on Day 2, yet the town lost both games. Exactly the same seeds met these criteria against each opponent. We count this outcome-selected subgroup once. Against the original opponent the other two switches went from a mafia elimination under M to an officer or civilian elimination under B. These were precisely the two wins lost by B.

In all 315 paired losses, B spared the genuine claimant on Day 2 and the mafia killed that officer on Night 3. Under M, that night's victim was a civilian in 251 cases and a different officer in 64. By the end of Day 3 the branches had equal numbers of officers in the former 251 cases. B retained an extra officer in the remaining 64. The immediate advantage in officer survival therefore often lasted only until the next night.

The difference in mafia casualties persisted more often. At termination B left one fewer mafia member alive in 191 pairs and two fewer in 44. The count was unchanged in 78 pairs and rose by one in two pairs. Across \emph{all} 2,264 losses against imitation, exactly one mafia member survived in 1,296 games under B (57.2\%) and 1,094 under M (48.3\%). The losses comprise identical seeds, so the shift cannot arise from comparing different sets of losing games.

Seed 244000146 illustrates the difference. Using B instead of M spares the genuine claimant and eliminates a mafia member on Day~2. The claimant dies on Night~3. Despite another two mafia eliminations, the town loses with one mafia member alive under B and three under M. The replication archive records both paths.

\section{Choosing a rule before play}\label{sec:regret}
Civilians who adopt a rule before learning the mafia's script can measure their loss against a benchmark that knows the script. We chose minimax regret~\cite{savage} for this exploratory analysis after inspecting the two blocks of 8,192 openings in Section~\ref{sec:holdouts}. For each night policy, let $W(r,a)$ denote the town win probability under rule $r$ and script $a$. The maximum regret of $r$ is
\[
 R(r)=\max_{a}\left[\max_{s\in\{\mathrm{N},\mathrm{B},\mathrm{P},\mathrm{M}\}}W(s,a)-W(r,a)\right].
\]
The benchmark knows the script and chooses one rule for all deals facing it. It cannot see the seed or the roles. We average over all openings in each cell before taking either maximum.

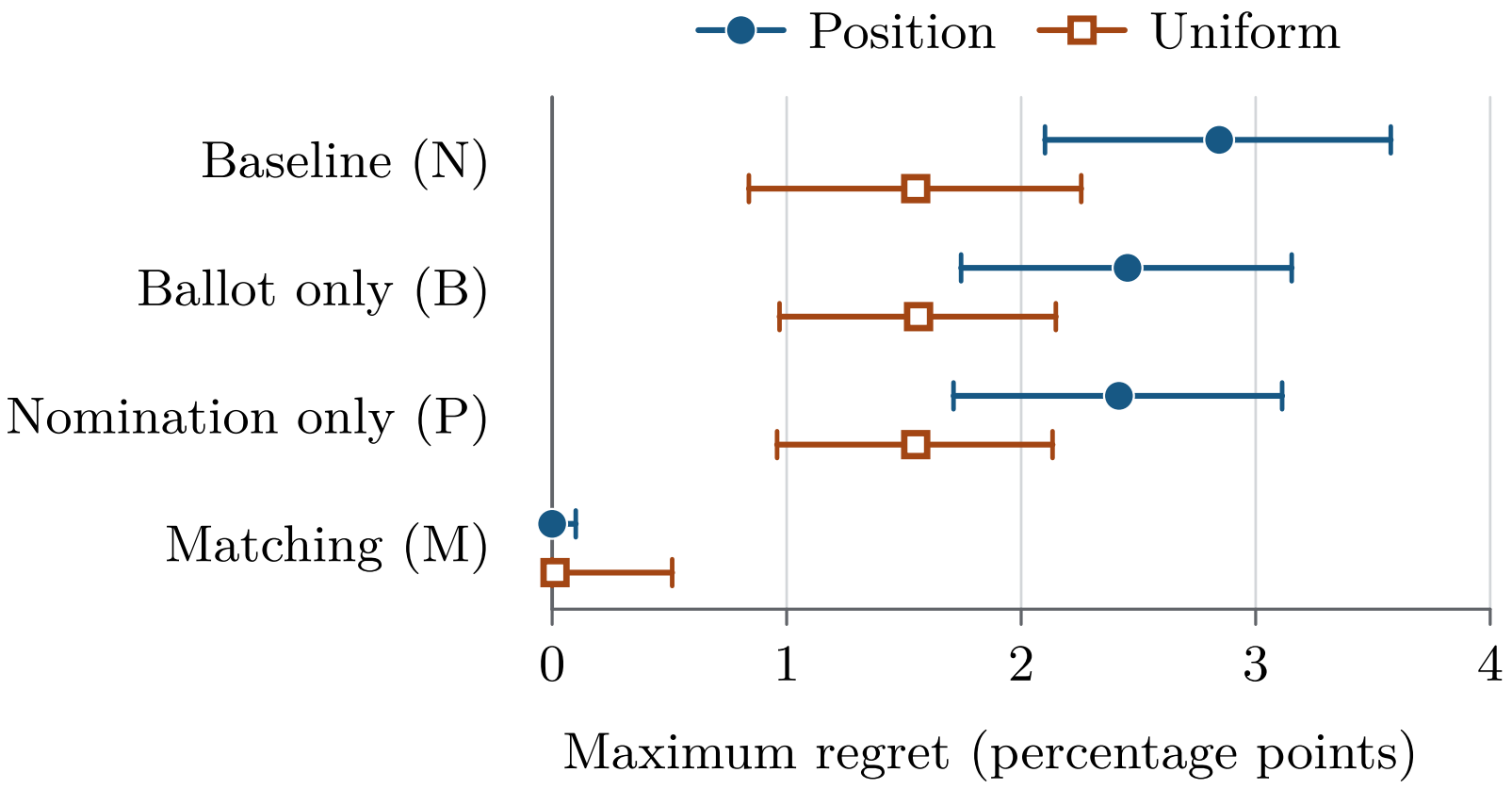
\begin{figure}[htbp]
\centering
\resizebox{.60\linewidth}{!}{%
\begin{tikzpicture}[paper]
  \foreach \y/\rule in {73/{Baseline (N)},52/{Ballot only (B)},31/{Nomination only (P)},10/{Matching (M)}}
    \node[left] at (74,\y) {\rule};
  \begin{scope}[xshift=84pt,x=38.5pt]
    \plotaxis{0}
    \pairplot{regret}{N}{73}
    \pairplot{regret}{B}{52}
    \pairplot{regret}{P}{31}
    \pairplot{regret}{M}{10}
  \end{scope}
  \legendpair{159}{95}
  \node at (156,-24) {Maximum regret (percentage points)};
\end{tikzpicture}%
}
\caption{Maximum regret across four mafia scripts. Lower is better. Bars give simultaneous 95\% bounds for all four rules under both night policies. The benchmark can condition on the script but must use the same rule for every opening against it.}
\Description{Matching has upper bounds of 0.101 and 0.512 percentage points. Every other rule has a lower bound above these values within its sample.}
\label{fig:regret}
\end{figure}

We bound both directions of a win reversal for every pair of rules, jointly across scripts and samples. For each of two night policies, four scripts, and six unordered pairs, we estimate two reversal probabilities. Each of the 96 probabilities receives a two-sided Clopper--Pearson interval with error $0.05/96$. Subtracting opposite endpoints gives bounds on each directed gain. We then maximize lower and upper bounds separately, including zero for keeping the same rule. The simultaneous 95\% adjustment covers the eight regrets but excludes selection of the criterion itself.

Matching tied for the most wins against every script under Position. Its estimated maximum regret was 0.000 points $[0.000,0.101]$. Under Uniform, M fell short only under Combined, where switching from N to M gained 32 wins and lost 33. The net shortfall of one game gives 0.012 points $[0.000,0.512]$. In contrast, B gave up 201 and 128 wins against Ballot, and P gave up 198 and 127 against Nomination. The smallest lower bound among N, B and P was 1.712 points under Position and 0.839 under Uniform. Both exceed the corresponding upper bound for M (Figure~\ref{fig:regret}).

Under Uniform, maximizing the minimum win count across scripts would favor N by one game (2,367 wins for N versus 2,366 for each evidence rule). Minimizing maximum regret favors M. Against Ballot, N won 127 fewer games than M, whereas M trailed the best rule by at most one game across all four scripts.

Under Combined, B, P, and M produced the same winners in both blocks. All three revert to N when both claimants are challenged. We therefore varied the fallback for this case while keeping M's definition of a challenge fixed.

\section{Resolving conflicting challenges}\label{sec:fallback}
\subsection{Independent draws between recommendations}
We denote the original matching rule by M$_0$. When both claimants face matching challenges, M$_0$ uses N. Under M$_1$, each eligible civilian independently chooses one of the two legal recommendations with equal probability. If N concentrates votes on a recommended officer, the draw can split that bloc. A civilian who would have voted for a third player must now vote for one of the two recommended targets.

On 8,192 new openings we crossed these rules with Ballot and Combined under both Position and Uniform. Each opening supplies eight outcomes. Write $g(a)=W(\mathrm{M}_1,a)-W(\mathrm{M}_0,a)$ and let
\[
D=g(\mathrm{Combined})-g(\mathrm{Ballot}).
\]
A positive $D$ means that randomization reduces the loss from adding an imitated nomination to an imitated ballot. We required positive lower bounds for both $g(\mathrm{Combined})$ and $D$ within a night policy. The six estimates share a 95\% family with 16 signed tail probabilities.

\begin{table}[htbp]
\setlength{\belowcaptionskip}{5pt}
\caption{Independent draws on 8,192 paired openings. Effects are in percentage points with simultaneous 95\% intervals for the six estimates. $D$ measures how much more the draw helps under Combined than under Ballot. Gains and losses count town win reversals from M$_0$ to M$_1$.}
\label{tab:fallback}
\centering\small\setlength{\tabcolsep}{3pt}
\begin{tabular*}{\textwidth}{@{\extracolsep{\fill}}llrrrrcc@{}}
\toprule
Night 2 & Script & M$_0$ wins & M$_1$ wins & Gains & Losses & $g(a)$ & $D$\\
\midrule
Position & Ballot   & 2,090 & 2,110 & 27 & 7 & $0.244\ [-0.058,0.544]$ & \\
         & Combined & 1,910 & 2,027 & 155 & 38 & $1.428\ [0.745,2.108]$ & $1.184\ [0.483,1.882]$\\
\midrule
Uniform  & Ballot   & 2,504 & 2,516 & 50 & 38 & $0.146\ [-0.345,0.638]$ & \\
         & Combined & 2,370 & 2,418 & 129 & 81 & $0.586\ [-0.158,1.329]$ & $0.439\ [-0.210,1.087]$\\
\bottomrule
\end{tabular*}
\end{table}
Under Combined (Table~\ref{tab:fallback}), M$_1$ gained 117 net town wins under Position and 48 under Uniform. Only Position cleared both thresholds. Under Uniform, both intervals include zero.

\paragraph{Baseline targets.}
We grouped openings by where eligible civilians would have voted under M$_0$ in the Combined arm. Under Position, the net gain was 131 wins where the baseline votes were already directed at the recommended players and $-14$ elsewhere. The corresponding counts under Uniform were 63 and $-15$. This exploratory split motivated a selective rule, which we tested on separate data.

\subsection{A selective rule on fresh openings}
M$_2$ computes N's choice at the civilian's turn using the actual public record, including earlier votes. If N would vote for either recommended player, the civilian uses the same fair draw as M$_1$. Otherwise the civilian keeps N's choice, including any abstention. The rule never consults a parallel game. A draw indexed by opening, day, phase and voter selects between recommendations ordered by claimant seat. All three rules preserve higher-priority decisions and the response to zero or one challenge.

We applied all three rules on each of 16,384 fresh openings, under both night policies and both scripts. This yields twelve outcomes per opening (196,608 in total), reusing M$_0$ when no such choice arises. We used the earlier split to approximate reversal probabilities and projected power for each contrast separately. For M$_2$ versus M$_1$, projected marginal power was 0.811 under Position and 0.915 under Uniform. We chose the smallest candidate sample size at which all four marginal projections reached 80\%.

The four primary contrasts compare M$_2$ to each alternative under Combined in each night policy. Each comparison uses \emph{every} opening. A gain over a comparator must have a positive simultaneous lower bound under both policies to support a claim across the two.

For a paired comparison let $d$ be the probability of different winners and $p$ the probability that M$_2$ wins given different winners. The payoff difference is $d(2p-1)$. We compute Clopper--Pearson intervals for $d$ from the number of disagreements and for $p$ from the number favoring M$_2$ conditional on that count. When the count is zero we use $[0,1]$ for $p$. We divide the error budget equally across the four contrasts, allocating 20\% to $d$ and 80\% to $p$. The corresponding one-sided errors are 0.00125 and 0.005. We take the extremes over the four corners of the resulting rectangle. A union bound gives at least 95\% simultaneous coverage without assuming independent arms.

\begin{table}[htbp]
\setlength{\belowcaptionskip}{5pt}
\caption{Resolving two challenges under joint imitation. All rows use the same 16,384 fresh openings. Gains and losses count paired reversals in favor of and against M$_2$. Differences in town win rates are in percentage points with simultaneous 95\% intervals for all four comparisons.}
\label{tab:select}
\centering\small\setlength{\tabcolsep}{3pt}
\begin{tabular*}{\textwidth}{@{\extracolsep{\fill}}lrrrcccc@{}}
\toprule
& \multicolumn{3}{c}{Town wins} & \multicolumn{2}{c}{Against M$_0$} & \multicolumn{2}{c}{Against M$_1$}\\
\cmidrule(lr){2-4}\cmidrule(lr){5-6}\cmidrule(l){7-8}
Night 2 & M$_0$ & M$_1$ & M$_2$ & Gains/losses & Difference & Gains/losses & Difference\\
\midrule
Position & 3,820 & 4,077 & 4,126 & 326 / 20 & $1.868\ [1.437,2.324]$ & 56 / 7 & $0.299\ [0.127,0.517]$\\
Uniform & 4,760 & 4,858 & 4,874 & 227 / 113 & $0.696\ [0.345,1.130]$ & 35 / 19 & $0.098\ [-0.035,0.298]$\\
\bottomrule
\end{tabular*}
\end{table}

\subsection{Town wins under joint imitation}
Under Combined, M$_2$ gained 306 net wins over M$_0$ under Position and 114 under Uniform (Table~\ref{tab:select}). Both simultaneous lower bounds exceed zero. Each comparison includes all 16,384 openings, including those where a claimant dies before the vote. Relative to M$_1$, M$_2$ gained 49 net wins under Position and 16 under Uniform. Only the Position interval excludes zero. The two intervals estimate gains within policies and leave the difference between policies unresolved.

Adding the nomination switch to Ballot reduced the number of town wins under M$_2$ by 143 under Position and 190 under Uniform. To compare this loss across rules, we subtracted M$_2$'s advantage under Ballot from its advantage under Combined for each comparator. Relative to M$_0$, the loss fell by 1.428 percentage points $[0.999,1.855]$ under Position and 0.397 $[-0.027,0.820]$ under Uniform.

\paragraph{Secondary and sensitivity analyses.}
Let $g_j(a)=W(\mathrm{M}_2,a)-W(\mathrm{M}_j,a)$ for $j=0,1$ and $D_j=g_j(\mathrm{Combined})-g_j(\mathrm{Ballot})$. The secondary family covers four Ballot gains and four reductions using 24 signed tails at one-sided error $0.05/48$. Ballot wins under M$_0$, M$_1$, M$_2$ were 4,197, 4,263, 4,269 under Position and 5,015, 5,055, 5,064 under Uniform.

\begin{table}[htbp]
\setlength{\belowcaptionskip}{5pt}
\caption{Secondary estimates in percentage points with simultaneous 95\% intervals. The last column separately checks the four primary results with signed tails (exploratory, eight probabilities at two-sided error $0.05/8$).}
\label{tab:secondary}
\centering\small\setlength{\tabcolsep}{3pt}
\begin{tabular*}{\linewidth}{@{\extracolsep{\fill}}llccc@{}}
\toprule
Night 2 & Comparator & $g_j(\mathrm{Ballot})$ & $D_j$ & Check for $g_j(\mathrm{Combined})$\\
\midrule
Position & M$_0$ & $0.439\ [0.246,0.630]$ & $1.428\ [0.999,1.855]$ & $[1.486,2.247]$\\
 & M$_1$ & $0.037\ [-0.064,0.137]$ & $0.262\ [0.043,0.479]$ & $[0.121,0.475]$\\
Uniform & M$_0$ & $0.299\ [-0.012,0.609]$ & $0.397\ [-0.027,0.820]$ & $[0.262,1.129]$\\
 & M$_1$ & $0.055\ [-0.091,0.200]$ & $0.043\ [-0.146,0.231]$ & $[-0.082,0.277]$\\
\bottomrule
\end{tabular*}
\end{table}

The signed-tail check gives the same four decisions as the primary analysis (Table~\ref{tab:secondary}). The interval for M$_2$ versus M$_1$ under Uniform still includes zero.

\subsection{Outside votes and runoff eligibility}
Across both scripts and night policies, civilians kept 5,726 of 20,739 eligible votes when both claims were challenged. Every vote they kept was against a claimant. Such votes can bring a third player into contention and deny either recommended target an outright plurality.

In the observed games, eligible voters within a given opening and policy combination either all kept their baseline votes or all used their own draws. Under Combined, all kept their votes in 612 of 1,644 openings with a decision under Position and 432 of 1,711 under Uniform. Each voter still applies the rule separately at their turn. Even in the 9,471 decisions where earlier ballots differed from the M$_0$ path, the live baseline selected the same target as on that path.

\paragraph{A change in the runoff candidates.}
In opening 258000187 under Position and Combined, officer 4 recommended mafia member 12, who recommended officer 7. Under M$_1$ four eligible civilians voted for 7 and one for 12. Officer 7 was eliminated seven to six and the town lost. Under M$_2$ all five voted for officer 4. Seats 4 and 12 tied with five votes each, leaving 7 outside the runoff with three. The runoff eliminated 12 by ten votes to three and the town won.

\paragraph{Runoffs and reversals.}
Under Combined, switching from M$_1$ to M$_2$ turned 56 town losses into wins under Position and 35 under Uniform. Of these gains, 43 and 27, respectively, involved a Day~2 runoff under M$_2$ alone. Most new runoffs left the game winner unchanged (224 of 267 under Position and 136 of 163 under Uniform). The first-round tally determined runoff eligibility throughout, so the paired outcomes reflect the votes and any ensuing runoff together.

In opening 258002653 under Position and Combined, five retained votes eliminated officer 9 outright, five to four to four. Under M$_1$ the town eliminated mafia member 3 by seven votes to six. The town won under M$_1$ and lost under M$_2$.

\section{Discussion and conclusion}
When the mafia imitated nominations alone, checking the ballot excluded nominations that the accused player failed to back with a vote. When the mafia imitated ballots alone, the earlier nomination served the same purpose. Under joint imitation, the accused player could coordinate both actions after hearing the accusation, and matching yielded the same winners as either simpler rule under both night policies. An earlier nomination deadline might limit coordination, though it would also deprive a falsely accused civilian of the opportunity to respond to a later accusation. Testing that tradeoff would require varying the deadline.

Under joint imitation, the selective rule improved on the original fallback under both night policies. Its advantage over always drawing between recommendations was clear under Position and remained uncertain under Uniform. In the paired games, retaining votes against a claimant sometimes changed which players faced a runoff. We evaluated M$_1$ and M$_2$ against Ballot and Combined. Extending the four-script regret comparison to these rules would also require their outcomes against Original and Nomination.

\paragraph{Opponent adaptation.}
The scripts exhibit two feasible responses. A mafia member can coordinate a nomination and ballot, or the team can remove a claimant overnight. Against the original Day~1 policy and N, the town won 1,015 of 8,192 games under Default, 1,884 under Position, and 1,441 under Influence. Default gave the mafia the most wins among these three night policies and removed every opportunity to use the record. The policy that most reduces a rule's gain over N need not maximize mafia wins, because the baseline payoff also changes.

For a fixed civilian rule and population of openings, adding opponent scripts can only lower or preserve the minimum town win rate. This bounds each rule's worst-case win rate from above but leaves the gap between rules facing different opponents undetermined. An adaptive mafia would have to learn which responses are profitable from its own observations, while civilians could adjust their play in turn. The win rates reported here describe play under the specified scripts, with equilibrium behavior left for future work.

\paragraph{Scope.}
The protected comparison creates an opportunity to use the evidence by changing the night victim. The unrestricted comparisons also account for how often that decision occurs. Their common returns show why an unchanged payoff can reflect which histories survive. These findings depend on the speaking order, victory condition, and specified strategies. Terminal survivor counts describe casualties. Estimating how often a loss could be reversed would require replaying legal alternatives from an earlier information state under a specified continuation policy.

\section{Code and data availability}\label{sec:code}
The \href{https://github.com/Y36366363/Mafia_Werewolf_Lab/blob/a0190fcba20abb438c9147ec10dd2aead66bcbe1/workshop/countervotes/REPRODUCE.md}{\textcolor{OriginalBlue}{\underline{replication guide}}} links the simulator, frozen protocols, and paired outcomes at \href{https://github.com/Y36366363/Mafia_Werewolf_Lab/commit/a0190fcba20abb438c9147ec10dd2aead66bcbe1}{\textcolor{OriginalBlue}{commit \texttt{a0190fc}}}. The eight disjoint blocks contain 73,728 openings before screening (Table~\ref{tab:archive}). Each uses 8,192 consecutive seeds except the last, which uses 16,384.

\begin{table}[htbp]
\setlength{\belowcaptionskip}{5pt}
\caption{Opening blocks and replication files. The last column gives the file stems in the package. The two screened samples retain 2,712 and 2,720 openings, respectively.}
\label{tab:archive}
\centering\small
\begin{tabular*}{\linewidth}{@{\extracolsep{\fill}}lllll@{}}
\toprule
First seed & Archive & Comparison & In this paper & Package\\
\midrule
244000000 & v51, v53 & Protected returns and paths & Tables~\ref{tab:wins} and~\ref{tab:days} & T1, v53\\
246000000 & v52 & Default coverage & Section~\ref{sec:coverage} & v52\\
248000000 & v54 & Unredirected night choices & Tables~\ref{tab:natural} and~\ref{tab:stages} & T4, v54\\
250000000 & v55 & Factorial switches & Tables~\ref{tab:factorial} and~\ref{tab:transitions} & v55, v55\_transitions\\
252000000 & v56 & Position & Table~\ref{tab:holdouts}, Figure~\ref{fig:holdouts} & T2, F2\\
254000000 & v57 & Uniform & Table~\ref{tab:holdouts}, Figure~\ref{fig:holdouts} & T2, F2\\
256000000 & v59 & Independent draws & Table~\ref{tab:fallback} & T5\\
258000000 & v60 & Selective draws & Tables~\ref{tab:select} and~\ref{tab:secondary} & T3, T6\\
\bottomrule
\end{tabular*}
\end{table}

The daily paths reuse the protected openings. The regret analysis (v58, Figure~\ref{fig:regret}, file F3) reuses the Position and Uniform blocks separately. To build a portable copy from the repository root, run
\begin{center}
\small\texttt{python workshop/countervotes/build\_replication.py replication.zip}
\end{center}
Extract the archive and follow the \href{https://github.com/Y36366363/Mafia_Werewolf_Lab/blob/a0190fcba20abb438c9147ec10dd2aead66bcbe1/workshop/countervotes/replication/README.md}{\textcolor{OriginalBlue}{\underline{installation and replay instructions}}}. Run \texttt{python run\_checks.py} from the extracted package to check the archives and paired estimates. The \href{https://github.com/Y36366363/Mafia_Werewolf_Lab/blob/a0190fcba20abb438c9147ec10dd2aead66bcbe1/workshop/countervotes/replication/RESULTS.md}{\textcolor{OriginalBlue}{\underline{result map}}} uses separate numbering for its six tables and three figures. Use Table~\ref{tab:archive} to locate the corresponding results. The case summaries and this paper number seats from one. The raw simulator indexes them from zero.

\section*{Use of generative AI}
The author used OpenAI's ChatGPT and Codex to help design follow-up comparisons, write and check analysis code, prepare figures, and draft and revise the manuscript. Gemini provided feedback on a draft. The game agents followed fixed scripts. No language model generated their decisions.

\end{document}